\documentclass[aip,jcp,amsmath,amssymb]{revtex4-2}
\usepackage[T1]{fontenc}
\usepackage{amsmath,amssymb,bm}
\usepackage{graphicx}
\usepackage{hyperref}
\hypersetup{hidelinks}

\begin{document}

\title{Thermomechanical Density Functional Theory of Nanoconfined Electrolytes with Finite-Size Zwitterions}

\author{Yury A. Budkov}
\email{ybudkov@hse.ru}
\affiliation{Laboratory of Multiscale Modeling of Molecular Systems, G.~A. Krestov Institute of Solution Chemistry of the Russian Academy of Sciences, Akademicheskaya St. 1, 153045 Ivanovo, Russia}
\affiliation{Laboratory of Computational Physics, HSE University, Tallinskaya St. 34, 123458 Moscow, Russia}
\affiliation{School of Applied Mathematics, HSE University, Tallinskaya St. 34, 123458 Moscow, Russia}

\author{Nikolai Kalikin}
\affiliation{Laboratory of Computational Physics, HSE University, Tallinskaya St. 34, 123458 Moscow, Russia}
\affiliation{Laboratory of Multiscale Modeling of Molecular Systems, G.~A. Krestov Institute of Solution Chemistry of the Russian Academy of Sciences, Akademicheskaya St. 1, 153045 Ivanovo, Russia}

\author{Petr E. Brandyshev}
\affiliation{Laboratory of Computational Physics, HSE University, Tallinskaya St. 34, 123458 Moscow, Russia}
\affiliation{School of Applied Mathematics, HSE University, Tallinskaya St. 34, 123458 Moscow, Russia}

\author{Victoria Vasileva}
\affiliation{Laboratory of Computational Physics, HSE University, Tallinskaya St. 34, 123458 Moscow, Russia}
\affiliation{Frumkin Institute of Physical Chemistry and Electrochemistry, Russian Academy of Sciences, 31-4 Leninsky Prospect, 119071 Moscow, Russia}

\author{Alexey Semenchuk}
\affiliation{Laboratory of Computational Physics, HSE University, Tallinskaya St. 34, 123458 Moscow, Russia}

\author{Ilia Kopanichuk}
\affiliation{Moscow Institute of Physics and Technology,
Dolgoprudny, Russia}

\begin{abstract}
We develop a thermomechanical density functional theory of electrolyte
solutions containing rigid finite-size zwitterions confined between
charged planar walls. The theory combines Rosenfeld's fundamental
measure theory, an explicit description of the spatially separated
molecular charge sites at the mean-field level, and a regularized
Green-function functional for ionic electrostatic correlations.
We derive the local normal stress, including a force-transfer
contribution due to the finite separation of molecular charges,
and establish local mechanical balance and numerical consistency
with the thermodynamic evaluation of the disjoining pressure.
Comparison with grand-canonical Monte Carlo simulations of
coarse-grained glycine and glycylglycine models and their uncharged
analogues demonstrates that ionic correlations substantially improve
the predicted pressure, partly through the redistribution of
counterions. The theory reproduces the opposite pressure responses
of charged and uncharged osmolytes and identifies enhanced
excluded-volume interactions as the dominant positive pressure
contribution for zwitterions. Near-wall enrichment of zwitterions
coexists with overall depletion from the pore, and the adsorption
Maxwell relation connects the pressure response to the pore-width
dependence of the osmolyte surface excess. For concentrated
zwitterion solutions, the theory underestimates the pressure
enhancement. At $1$~M, the overestimation of the reservoir
pressure, which is independent of the molecular dipole moment at
fixed composition and diameter in the present theory, accounts
for more than half of the disjoining-pressure discrepancy.
The results motivate the inclusion of zwitterionic charge 
fluctuations in the correlation functional.
\end{abstract}

\maketitle

\section{Introduction}
The disjoining pressure of an electrolyte confined between charged walls is defined as the difference between the normal pressure in the pore and the pressure of a bulk reservoir at the same temperature and chemical potentials \cite{SmithBorkovecTrefalt2020}. Experimental studies have demonstrated that zwitterionic osmolytes can accumulate at charged interfaces and modify intersurface forces, with the observed response depending on the osmolyte and its concentration \cite{Ridwan2022,HallettAggPerkin2023}. Owing to their spatially separated oppositely charged groups and finite molecular size, zwitterions influence the structure and mechanical properties of the confined solution through both electrostatic and excluded-volume interactions. In narrow pores, these effects are closely coupled.

A modified Poisson--Boltzmann theory predicted an increase in the disjoining pressure upon addition of zwitterionic osmolytes to an aqueous electrolyte.\cite{Vasileva2025} However, this theory treats excluded-volume interactions within a local approximation and neglects intermolecular electrostatic correlations. Grand-canonical Monte Carlo simulations presented in a companion study confirm the predicted enhancement of repulsion and reveal important features of the microscopic structure of the confined solution.\cite{Semenchuk2026} In particular, near-wall enrichment of zwitterions coexists with their overall depletion from the pore. The pressure increase is associated primarily with enhanced hard-core interactions between zwitterions and counterions, whereas uncharged analogues reduce the disjoining pressure. These findings motivate the development of a theoretical framework that accounts for nonlocal excluded-volume interactions and electrostatic correlations.

Rosenfeld's fundamental measure theory (FMT) provides a nonlocal description of excluded-volume interactions in hard-sphere mixtures by expressing the excess free energy in terms of weighted densities\cite{Rosenfeld1989,Roth2010}. For electrolyte solutions, FMT has been combined with electrostatic correlation functionals based on the mean spherical approximation, yielding accurate predictions of ionic density profiles over a wide range of electrolyte compositions\cite{RothGillespie2016,Voukadinova2018}. More comprehensive descriptions of electrochemical interfaces have been developed within hybrid density-potential and density-potential-polarization functional theories, incorporating the electronic response of electrodes, solvent polarization, and ion-solvent correlations\cite{HuangChenEikerling2021,Huang2021,Zhang2025,ZhangHuang2026}. These developments demonstrate the importance of nonlocal interactions in describing the structure and thermodynamics of electrolytes near charged interfaces and under spatial confinement. In electrolyte solutions containing zwitterionic osmolytes, an additional ingredient is the molecular description of the polar solute.

The electrostatic interaction of a zwitterion with its surroundings depends on the spatial distribution of its molecular charges. The point-dipole approximation replaces the potential difference between the charge sites by a coupling to the local electric field and is therefore applicable when the field varies weakly over the molecular dimensions. Maset and Bohinc developed a mean-field theory of finite-length dipoles confined between charged walls, explicitly accounting for molecular orientations and their nonlocal coupling to the electrostatic potential \cite{MasetBohinc2007}. Related approaches have been applied to rigid rodlike ions with distributed charges \cite{BohincRescicMasetMay2011}, stiff zwitterionic polymers mediating interactions between charged surfaces \cite{BohincRescicLue2016}, and lipid head groups within density-functional models of electric double layers \cite{BohincSpadinaRescic2022}. These developments are reviewed in Ref.~\cite{BohincBossaMay2017}.

Statistical field theory has also been applied to fluids containing point and finite-size dipoles, providing a framework for describing their polarization response and electrostatic correlations \cite{Abrashkin2007,BudkovKolesnikovKiselev2015,BuyukdagliBlossey2014,Buyukdagli2015,Budkov2018,Budkov2020PCCP}. Related theoretical studies have examined the influence of permanent ionic dipole moments and molecular polarizability on the structure and differential capacitance of electric double layers \cite{BudkovSergeevZavarzinKolesnikov2020,BudkovZavarzinKolesnikov2021}. In the present work, the finite separation of the two oppositely charged sites of electrically neutral zwitterions is retained explicitly in the mean electrostatic energy. The solvent is represented by a dielectric continuum, while both ions and zwitterions are treated as particles of finite size.

A field-theoretical description of electrostatic correlations in electrolyte solutions connects the correlation free energy with the ionic self-energies through the electrostatic Green function \cite{Wang2010,BudkovKalikin2024}. For molecular systems with chemically connected charge sites, the self-energy additionally depends on the intramolecular structure, as demonstrated for polyelectrolytes by Shen and Wang \cite{ShenWang2017}. In confined electrolytes, the spatial variation of ionic correlations can substantially affect both the structure of electric double layers and the forces between charged surfaces \cite{AgrawalWang2022,AgrawalCarraroWang2024}. Recent variational approaches have also incorporated correlations between ions and solvent dipoles within a one-loop approximation \cite{Bruch2024,Bruch2025}. In view of the pronounced spatial inhomogeneity of the confined solutions considered here, we employ a regularized Green-function functional that explicitly accounts for the spatial variation of ionic screening and provides a common variational basis for determining equilibrium density profiles and mechanical stresses. As a first approximation, the fluctuation operator includes the charge response of free ions, while correlations associated with the molecular charge sites of zwitterions are neglected.

Once the equilibrium structure of the confined solution is determined, a central question concerns the mechanical forces acting on the confining walls and their microscopic origin. The disjoining pressure can be obtained from the derivative of the equilibrium grand potential with respect to the wall separation or, alternatively, by integrating the adsorption Maxwell relation along a path in the space of chemical potentials \cite{EvansParry1990,EvansHendersonRoth2004}. Although these thermodynamic routes yield the total disjoining pressure, they do not directly resolve its individual mechanical contributions or their spatial distributions. A local stress tensor provides such a decomposition, relating the disjoining pressure to the underlying intermolecular interactions.

The microscopic foundation of the stress tensor was established by Irving and Kirkwood \cite{IrvingKirkwood1950}. Within a thermomechanical framework, stress tensors associated with modified Poisson-Boltzmann theories for general reference fluids, including ion-dipole mixtures, were derived by Budkov and Kolesnikov \cite{BudkovKolesnikov2022}. Subsequent extensions incorporated electrostatic correlations in inhomogeneous Coulomb fluids \cite{BrandyshevBudkov2023Noether,BudkovBrandyshev2023}. The mechanical effects associated with nonlocal excluded-volume interactions have also been investigated within FMT \cite{KonigRothMecke2004}, including a recent thermomechanical derivation of the local stress tensor for Rosenfeld's functional \cite{BudkovKalikin2026}. In the case of rigid zwitterions with spatially separated charge sites, the transmission of electrostatic forces from the charge sites to the molecular centers gives rise to an additional configurational contribution to the stress tensor. A consistent description of the confined solution therefore requires combining these mechanical contributions within a unified variational framework.

In this work, we develop a classical density functional theory for electrolytes containing finite-size zwitterions confined between charged planar walls. The grand-potential functional combines Rosenfeld's fundamental measure theory, a mean-field description of the spatially separated molecular charges, and a Green-function correction accounting for ionic correlations. Within the thermomechanical framework, we derive the corresponding local normal stress and establish its consistency with the equilibrium equations and the thermodynamic expression for the disjoining pressure. The theoretical predictions for the disjoining pressure, density profiles, molecular orientations, and osmolyte partitioning are compared with the Monte Carlo simulations presented in the companion study \cite{Semenchuk2026}. Particular attention is paid to the interplay between electrostatic and excluded-volume interactions and to the role of the bulk reservoir thermodynamics in determining the osmolyte-induced pressure response.

\section{Theory}\label{sec:theory}

\subsection{Molecular model and electrostatic variables}\label{sec:th_model}

\begin{figure}
    \centering
    \includegraphics[width=\linewidth]{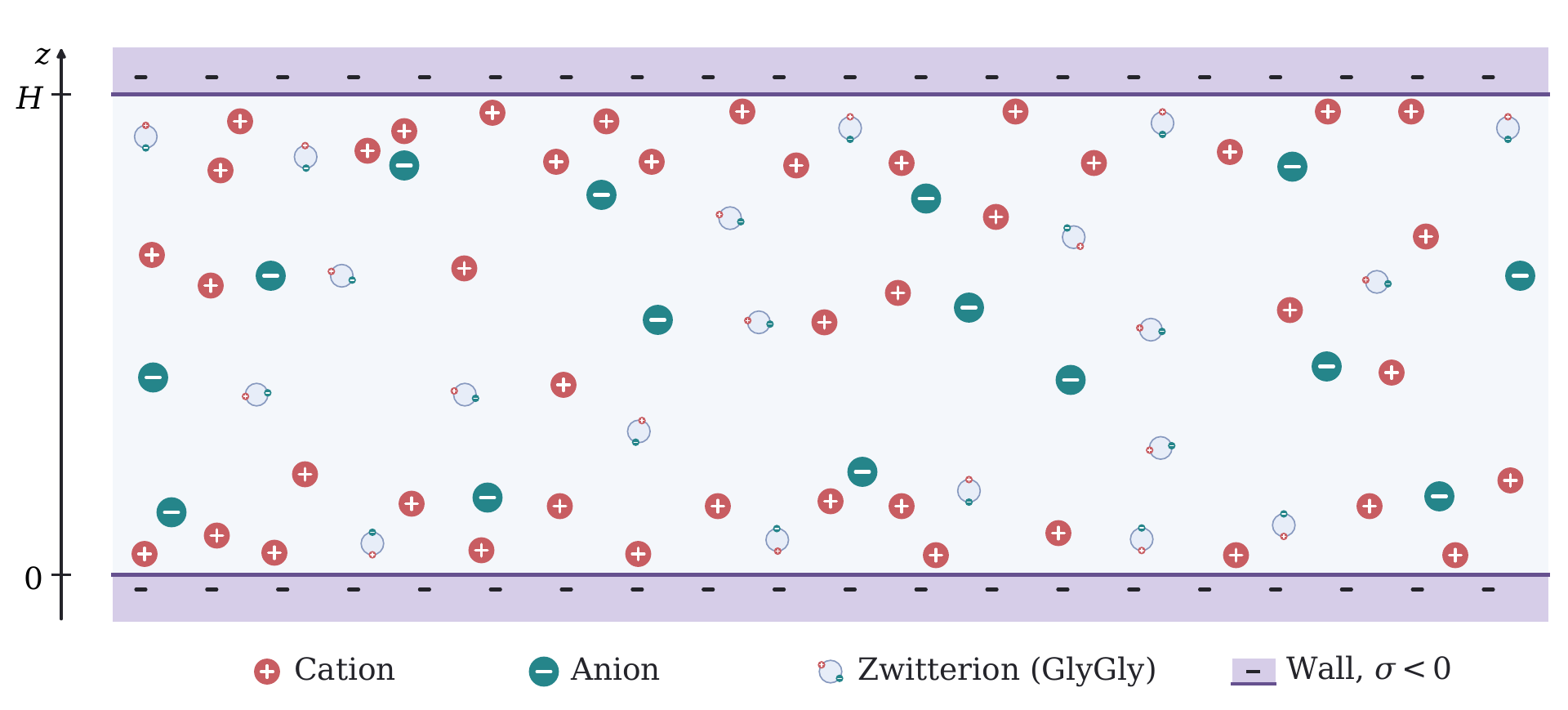}
    \caption{Schematic representation of an electrolyte solution
    containing finite-size zwitterions confined between two
    parallel hard walls at $z=0$ and $z=H$, carrying a uniform
    surface charge density $\sigma<0$. The zwitterions are
    represented by rigid hard spheres with two oppositely
    charged sites at their poles. The relative hard-sphere diameters shown are those of Na$^+$, Cl$^-$, and the GlyGly model; the particle positions and pore width are schematic.}
    \label{fig:system_schematic}
\end{figure}

We consider an electrolyte solution confined between two parallel hard
walls at $z=0$ and $z=H$, each carrying a uniform, fixed surface charge
density $\sigma$. The solution contains monovalent cations, anions,
and zwitterions, denoted by $i=+,-,s$, respectively. Water is represented
by a dielectric continuum with permittivity
$\varepsilon=\varepsilon_0\varepsilon_{\mathrm w}$.
The ions are modeled as hard spheres of radii $R_+$ and $R_-$
carrying charges $+e$ and $-e$, respectively, where $e$ is the
elementary charge. A zwitterion is represented by a rigid hard sphere
of radius $R_s$ with two opposite charges $\pm e$ at its poles,
separated by a distance $\ell_s=2R_s$, giving a dipole moment
$p_s=e\ell_s$. The calculations are performed at $T=298$~K and
$\varepsilon_{\mathrm w}=78$, corresponding to a Bjerrum length
$\ell_{\mathrm B}=e^2/(4\pi\varepsilon k_{\mathrm B}T)=0.7189$~nm.
The effective hard-sphere diameters $d_i=2R_i$ are
$d_+=0.662$~nm and $d_-=0.766$~nm for the hydrated sodium and chloride ions,
respectively, and $d_s=0.354$ and $0.575$~nm for the glycine and
glycylglycine models. The corresponding molecular dipole moments
are $17$ and $27.6$~D. The glycine and glycylglycine models are hereafter denoted by Gly and GlyGly, respectively. Their uncharged analogues, denoted by $q=0$, are obtained by setting the charges at the molecular poles to zero while retaining the same hard-sphere
diameters. The companion Monte Carlo model uses the same
molecular diameters and charge locations, but includes discrete wall
charges and additional short-range exclusions at the zwitterionic
charge sites~\cite{Semenchuk2026}. A schematic representation of the confined system is shown in Fig.~\ref{fig:system_schematic}.

We denote the number densities of free ions by $n_+(z)$ and $n_-(z)$,
and the orientationally resolved number density of zwitterion centers
by $f_s(Z,u)$. The unit vector $\hat{\mathbf u}$ points from the
negative to the positive charge, and $u=\hat{\mathbf u}\cdot\mathbf e_z
=\cos\theta$, where $\mathbf e_z$ is the unit vector normal to the
walls. Owing to azimuthal symmetry, the normalized solid-angle measure
$d\Omega_{\hat{\mathbf u}}/(4\pi)$ reduces to $du/2$. Thus,
\begin{equation}
 n_s(Z)=\frac{1}{2}\int_{-1}^{1}du\,f_s(Z,u),\quad
 f_s(Z,u)=n_s(Z)w(u|Z),\quad
 \frac{1}{2}\int_{-1}^{1}du\,w(u|Z)=1.
 \label{eq:th_orient_norm}
\end{equation}
Here $w(u|Z)$ is the conditional orientational distribution.
The center densities $n_i(z)$ vanish outside the accessible
intervals $R_i<z<H-R_i$.
Introducing $a=\ell_s/2$, the positions of the two charge sites
of a zwitterion are given by $Z+au$ and $Z-au$.
Its mean-field electrostatic energy is
\begin{equation}
 U_s(Z,u)=e\big(\psi(Z+au)-\psi(Z-au)\big)
 =-e\int_{Z-au}^{Z+au}E(t)\,dt,
 \quad E(z)=-\psi'(z).
 \label{eq:th_molecular_energy}
\end{equation}

The charge density of the mobile components is
\begin{align}
 \rho_{\mathrm m}(z)={}&e(n_+(z)-n_-(z))\nonumber\\
 &+\frac{e}{2}\int_{-\infty}^{\infty}dZ\int_{-1}^{1}du\,
 f_s(Z,u)\big(\delta(z-Z-au)-\delta(z-Z+au)\big).
 \label{eq:th_charge_density}
\end{align}
The electrostatic potential inside the pore satisfies
\begin{equation}
 -\varepsilon\psi''(z)=\rho_{\mathrm m}(z),\quad
 \varepsilon E(0^+)=\sigma,\quad
 \varepsilon E(H^-)=-\sigma.
 \label{eq:th_poisson}
\end{equation}
Since the net charge of each zwitterion is zero, the global
electroneutrality condition reads
\begin{equation}
 2\sigma+e\int_0^H dz\,(n_+(z)-n_-(z))=0.
 \label{eq:th_neutrality}
\end{equation}

Denoting the zwitterionic contribution to
Eq.~\eqref{eq:th_charge_density} by $\rho_s(z)$, we introduce
the polarization density
\begin{equation}
 P_s(z)={}\frac{e}{2}\int_{-\infty}^{\infty}dZ
 \int_{-1}^{1}du\,f_s(Z,u)\,\operatorname{sgn}(u)
 \chi_{[\min(Z-au,Z+au),\,\max(Z-au,Z+au)]}(z),
 \label{eq:th_polarization}
\end{equation}
where the indicator function
\begin{equation}
 \chi_{[z_1,z_2]}(z)=
 \begin{cases}
  1,&z_1\leq z\leq z_2,\\
  0,&\text{otherwise}
 \end{cases}
 \label{eq:th_indicator}
\end{equation}
equals unity when the segment connecting the two charge sites
intersects the plane at $z$. Since $\rho_s(z)=-P_s'(z)$, the electric displacement
$D(z)=\varepsilon E(z)+P_s(z)$ satisfies
\begin{equation}
 D'(z)=e(n_+(z)-n_-(z)),\quad
 D(z)=\sigma+e\int_0^z dt\,(n_+(t)-n_-(t)).
 \label{eq:th_displacement}
\end{equation}

\subsection{Grand-potential functional and fundamental measure theory}
\label{sec:th_functional}

At fixed temperature and chemical potentials, the grand-potential
functional reads
\begin{align}
 \Omega={}&F_{\mathrm{id}}+F_{\mathrm{FMT}}+F_{\mathrm{MF}}+F_{\mathrm{cor}}^{\mathrm{ion}}
 -\sum_{i\in\{+,-\}}\mu_i\int d^3r\,n_i(\mathbf r)
 \nonumber\\
 &-\frac{\mu_s}{4\pi}\int d^3R\int d\Omega_{\mathbf u}
 f_s(\mathbf R,\mathbf u)+F_{\mathrm{ext}}.
 \label{eq:th_grand_potential}
\end{align}
Here $\mu_i$ are the chemical potentials fixed by the common bulk
reservoir, and $F_{\mathrm{ext}}$ accounts for the hard-wall
external potentials. The latter are implemented by restricting
the molecular center densities to their accessible intervals
$R_i<z<H-R_i$.

The ideal term per unit wall area $\mathcal A$ reads
\begin{align}
 \frac{\beta F_{\mathrm{id}}}{\mathcal A}={}&
 \sum_{i\in\{+,-\}}\int_0^H dz\,
 n_i(z)\big(\ln(n_i(z)\Lambda_i^3)-1\big)\nonumber\\
 &+\frac{1}{2}\int_0^H dZ\int_{-1}^{1}du\,
 f_s(Z,u)\big(\ln(f_s(Z,u)\Lambda_s^3)-1\big),
 \label{eq:th_ideal}
\end{align}
where $\beta=(k_{\mathrm B}T)^{-1}$, $k_{\mathrm B}$ is Boltzmann's
constant, $\Lambda_i$ is the thermal wavelength of species $i$. The orientation measure is normalized according to Eq.~\eqref{eq:th_orient_norm}, and the corresponding constant is absorbed into $\mu_s$.

For the hard-sphere excess free energy we use the original Rosenfeld
functional,\cite{Rosenfeld1989}
\begin{equation}
 \beta F_{\mathrm{FMT}}=\int d^3r\,\Phi(\mathbf r),
 \label{eq:th_fmt_functional}
\end{equation}
where, in planar geometry,
\begin{align}
 \Phi(z)={}&-m_0(z)\ln(1-m_3(z))
 +\frac{m_1(z)m_2(z)-v_1(z)v_2(z)}{1-m_3(z)}\nonumber\\
 &+\frac{m_2^3(z)-3m_2(z)v_2^2(z)}{24\pi(1-m_3(z))^2}.
 \label{eq:th_phi}
\end{align}
The scalar and vector weighted densities are defined as
\begin{align}
 m_\alpha(z)&=\sum_{i\in\{+,-,s\}}\int_{-\infty}^{\infty}dt\,
 n_i(t)\overline\omega_\alpha^{(i)}(z-t),\quad \alpha=0,1,2,3,
 \label{eq:th_weights}\\
 v_j(z)&=\sum_{i\in\{+,-,s\}}\int_{-\infty}^{\infty}dt\,
 n_i(t)\overline\omega_{v_j}^{(i)}(z-t),\quad j=1,2.
 \label{eq:th_vweights}
\end{align}
The planar weight functions have the form
\begin{subequations}\label{eq:th_planar_weights}
\begin{align}
 \overline\omega_3^{(i)}(t)&=\pi(R_i^2-t^2)\Theta(R_i-|t|),\\
 \overline\omega_2^{(i)}(t)&=2\pi R_i\Theta(R_i-|t|),\\
 \overline\omega_1^{(i)}(t)&=\frac{1}{2}\Theta(R_i-|t|),\\
 \overline\omega_0^{(i)}(t)&=\frac{\Theta(R_i-|t|)}{2R_i},\\
 \overline\omega_{v_1}^{(i)}(t)&=\frac{t}{2R_i}\Theta(R_i-|t|),\\
 \overline\omega_{v_2}^{(i)}(t)&=2\pi t\Theta(R_i-|t|).
\end{align}
\end{subequations}
Here $\Theta(x)$ is the Heaviside step function.
The weighted densities include contributions from all three
species. In particular, the hard-sphere free energy depends on
the zwitterion center density $n_s(z)$, independently of the
molecular orientations.

Functional differentiation yields the FMT contribution to the
chemical potential of species $i$,
\begin{equation}
 \mu_i^{\mathrm{FMT}}(z)=k_{\mathrm B}T\int_{-\infty}^{\infty}dt\,
 \bigg(\sum_{\alpha=0}^{3}\Phi_\alpha(t)
 \overline\omega_\alpha^{(i)}(t-z) +\sum_{j=1}^{2}\Phi_{v_j}(t)
 \overline\omega_{v_j}^{(i)}(t-z)\bigg),
 \label{eq:th_fmt_mu}
\end{equation}
where $\Phi_\alpha=\partial\Phi/\partial m_\alpha$ and
$\Phi_{v_j}=\partial\Phi/\partial v_j$.

The mean-field electrostatic energy includes the contributions
from both the mobile charges and the fixed surface charges.
For the electroneutral planar system considered here, it reads
\begin{equation}
 \frac{F_{\mathrm{MF}}}{\mathcal A}
 =\frac{\varepsilon}{2}\int_0^H dz\,E^2(z).
 \label{eq:th_mean_energy}
\end{equation}
up to geometry-independent self-energy contributions.

\subsection{Ionic correlation functional}\label{sec:th_green}

The electrostatic correlations of free ions are described by
the operators
\begin{align}
 \mathcal L_0&=-\varepsilon\nabla^2,\\
 \mathcal L&=-\varepsilon\nabla^2
 +\beta e^2(n_+(\mathbf r)+n_-(\mathbf r)),\\
 G_0&=\mathcal L_0^{-1},\quad G=\mathcal L^{-1},
 \label{eq:th_greenoperators}
\end{align}
and by the regularized functional determinant~\cite{BudkovKalikin2024}
\begin{align}
 F_{\mathrm{cor}}^{\mathrm{ion}}=\frac{k_{\mathrm B}T}{2}
 \operatorname{Tr}\Big\{\ln(\mathcal L\mathcal L_0^{-1})
 -\mathcal L_0^{-1}\beta e^2(n_+(\mathbf r)+n_-(\mathbf r))\Big\}.
 \label{eq:th_determinant}
\end{align}
Here $\operatorname{Tr}$ denotes the functional trace over spatial
modes, and the product of the local function $\beta e^2(n_+(\mathbf r)+n_-(\mathbf r))$
with $G_0$ is understood as an operator product.
The linear subtraction removes the bare ionic self-energy,
with the reference Green function given by
$G_0(\mathbf r,\mathbf r')=
1/(4\pi\varepsilon|\mathbf r-\mathbf r'|)$. The fluctuation operator contains the local ideal-gas
susceptibility of free ions, neglecting the charge fluctuations
of zwitterions and the nonlocal hard-sphere density response.

Functional differentiation of Eq.~\eqref{eq:th_determinant}
yields the correlation contributions to the chemical potentials,
\begin{equation}
 \mu_+^{\mathrm{cor}}(z)=\mu_-^{\mathrm{cor}}(z)
 =\frac{e^2}{2}\lim_{\mathbf r'\to\mathbf r}
 (G(\mathbf r,\mathbf r')-G_0(\mathbf r,\mathbf r')),
 \quad \mu_s^{\mathrm{cor}}=0.
 \label{eq:th_cor_mu}
\end{equation}
The coincident-point limit is taken after the subtraction.
This expression corresponds to the screened ionic
self-energy \cite{Wang2010}. Although the correlation functional has no direct dependence
on the zwitterion density, it affects the zwitterion distribution
indirectly through the ionic density profiles and the mean
electrostatic potential.    

In planar geometry, the Green function is represented as
\begin{equation}
 G(\mathbf r,\mathbf r')=\frac{1}{\varepsilon}
\int  \frac{d^2q}{(2\pi)^2}\,
 e^{i\mathbf q\cdot(\mathbf r_\parallel-\mathbf r_\parallel')}
 g_q(z,z'),
 \label{eq:th_green_fourier}
\end{equation}
where $\mathbf q$ is the wave vector parallel to the walls,
$q=|\mathbf q|$, and
\begin{equation}
 \big(-\partial_z^2+q^2+\kappa^2(z)\big)g_q(z,z')
 =\delta(z-z'),\label{eq:th_green_ode} \qquad \kappa^2(z)=4\pi\ell_{\mathrm B}(n_+(z)+n_-(z)).
\end{equation}
Here $\kappa(z)$ is the local ionic screening parameter.
The walls are impermeable to ions and zwitterions, and the
exterior half-spaces are assumed to have the same dielectric
permittivity as the fluid inside the pore. Outside the pore,
$\kappa(z)=0$. Continuity of the Green function and its
normal derivative at the walls, together with the decay
of the exterior solutions at infinity, yields the Robin
boundary conditions
\begin{equation}
 \partial_zg_q(0,z')=qg_q(0,z'),\quad
 \partial_zg_q(H,z')=-qg_q(H,z'),\quad q>0.
 \label{eq:th_robin}
\end{equation}

In the absence of screening, these conditions yield
the reference Green function
$g_q^{(0)}(z,z')=e^{-q|z-z'|}/(2q)$.
Fixing the mean surface charge does not impose Neumann
boundary conditions on the nonzero lateral fluctuation modes.
This model neglects dielectric contrast and the electronic
polarization of the confining surfaces.
The correlation contribution to the ionic chemical potentials
then takes the form
\begin{equation}
 \beta\mu_\pm^{\mathrm{cor}}(z)=\ell_{\mathrm B}
 \int_0^\infty dq\,q\left(g_q(z,z)-\frac{1}{2q}\right).
 \label{eq:th_cor_mu_planar}
\end{equation}
The functional determinant in
Eq.~\eqref{eq:th_determinant} can be evaluated by solving
the auxiliary initial-value problem
\begin{equation}
 y_q''(z)=(q^2+\kappa^2(z))y_q(z),\quad
 y_q(0)=1,\quad y_q'(0)=q.
 \label{eq:th_determinant_ivp}
\end{equation}
The resulting determinant ratio and correlation free energy
per unit wall area read
\begin{equation}
 \Delta_q=\frac{y_q'(H)+qy_q(H)}{2qe^{qH}},
 \quad
 \frac{\beta F_{\mathrm{cor}}^{\mathrm{ion}}}{\mathcal A}
 =\frac{1}{4\pi}\int_0^\infty dq\,q
 \left(\ln\Delta_q-\frac{1}{2q}\int_0^H dz\,\kappa^2(z)\right),
 \label{eq:th_determinant_planar}
\end{equation}
where $\Delta_q$ is the ratio of the screened and reference
one-dimensional operator determinants evaluated with the same
boundary conditions.

\subsection{Equilibrium equations and elimination of orientations}
\label{sec:th_equilibrium}

Variation of the grand potential with respect to the ionic densities
gives, within their accessible intervals,
\begin{equation}
 k_{\mathrm B}T\ln(n_\pm(z)\Lambda_\pm^3)
 +\mu_\pm^{\mathrm{FMT}}(z)
 \pm e\psi(z)+\mu_\pm^{\mathrm{cor}}(z)=\mu_\pm.
 \label{eq:th_el_ions}
\end{equation}
Variation with respect to the orientationally resolved density gives
\begin{equation}
 k_{\mathrm B}T\ln(f_s(Z,u)\Lambda_s^3)
 +\mu_s^{\mathrm{FMT}}(Z)+U_s(Z,u)=\mu_s.
 \label{eq:th_el_dipoles}
\end{equation}
Since FMT depends on the molecular center density but not directly
on the orientation, the conditional orientational distribution is
\begin{align}
 w(u|Z)&=\frac{\exp(-\beta U_s(Z,u))}{Q_s(Z)},\\
 Q_s(Z)&=\frac{1}{2}\int_{-1}^{1}du
 \exp\left\{-\beta e(\psi(Z+au)-\psi(Z-au))\right\},
 \label{eq:th_orient_Q}
\end{align}
and the equation for the center density becomes
\begin{equation}
 k_{\mathrm B}T\ln(n_s(Z)\Lambda_s^3)
 +\mu_s^{\mathrm{FMT}}(Z)-k_{\mathrm B}T\ln Q_s(Z)=\mu_s.
 \label{eq:th_el_s}
\end{equation}
The function $Q_s(Z)$ is the orientational partition function of a
single zwitterion at a prescribed center position $Z$ in the mean
electrostatic potential; its value is unity in zero field. The mean orientational projection is given by
\begin{equation}
 \langle\cos\theta\rangle_s(Z)
 =\frac{1}{2}\int_{-1}^{1}du\,u w(u|Z).
 \label{eq:th_orient_moment}
\end{equation}
The equilibrium density profiles $n_+(z)$, $n_-(z)$, and
$n_s(z)$ and the mean electrostatic potential $\psi(z)$
are determined by solving Eqs.~\eqref{eq:th_el_ions}
and \eqref{eq:th_el_s} self-consistently with the Poisson
and Green-function equations, Eqs.~\eqref{eq:th_poisson}
and \eqref{eq:th_green_ode}, using the FMT and correlation
chemical potentials given by Eqs.~\eqref{eq:th_fmt_mu}
and \eqref{eq:th_cor_mu_planar}, respectively.

At fixed particle densities and surface charge density,
the electrostatic functional is concave in $\psi$:
\begin{equation}
 \frac{\mathcal J_{\mathrm{el}}(\psi)}{\mathcal A}
 =-\frac{\varepsilon}{2}\int_0^H dz\,(\psi'(z))^2
 +\int_0^H dz\,\rho_{\mathrm m}(z)\psi(z)
 +\sigma\psi(0)+\sigma\psi(H).
 \label{eq:th_concave_field}
\end{equation}
For an electroneutral system, this functional is invariant
under a constant shift of the electrostatic potential.
The potential reference is chosen consistently with the
reservoir chemical potentials.
The equilibrium solution is obtained by maximizing
$\mathcal J_{\mathrm{el}}$ with respect to $\psi$ and
minimizing the resulting grand potential with respect
to the particle density profiles subject to global
electroneutrality.

\subsection{Normal stress and disjoining pressure}\label{sec:th_stress}

The local normal pressure is obtained by varying the
grand-potential functional under an infinitesimal deformation
along the $z$ direction. Away from the hard-wall contact
planes, it takes the form
\begin{align}
 P_N(z)={}&k_{\mathrm B}T(n_+(z)+n_-(z)+n_s(z))
 +P_{\mathrm{FMT}}(z)\nonumber\\
 &-\frac{\varepsilon}{2}E^2(z)
 +P_{\mathrm{ch}}(z)+P_{\mathrm{cor}}(z).
 \label{eq:th_pressure_decomp}
\end{align}
We adopt the stress convention $\sigma_{zz}=-P_N$.

The FMT contribution to the normal pressure follows from the
deformation of the nonlocal weighted-density functional.
For a planar hard-sphere mixture, it reads
\cite{BudkovKalikin2026}
\begin{align}
 \frac{P_{\mathrm{FMT}}(z)}{k_{\mathrm B}T}={}&-\Phi(z)
 -\sum_{i\in\{+,-,s\}}\int_{-\infty}^{\infty}dt\,t\int_0^1d\lambda\,
 n_i(z-\lambda t)\nonumber\\
 &\times\Bigg(\sum_{\alpha=0}^{3}
 \Phi_\alpha(z+(1-\lambda)t)
 \frac{d\overline\omega_\alpha^{(i)}(t)}{dt}\nonumber\\
 &\qquad+\sum_{j=1}^{2}
 \Phi_{v_j}(z+(1-\lambda)t)
 \frac{d\overline\omega_{v_j}^{(i)}(t)}{dt}\Bigg).
 \label{eq:th_pressure_fmt}
\end{align}
The integration over $\lambda$ distributes the nonlocal
contribution along the segment connecting the two spatial
points. The derivatives of the weight functions include
distributional contributions at the boundaries of their
support, $t=\pm R_i$, which are essential for recovering
the correct bulk limit and local mechanical balance.

The finite separation of the zwitterionic charge sites gives rise
to an additional configurational contribution to the normal stress,
associated with the transmission of electrostatic forces from
the charge sites to the molecular centers:
\begin{align}
 P_{\mathrm{ch}}(z)={}&-\frac{e}{2}\int_{-\infty}^{\infty}dZ\int_{-1}^{1}du\,
 f_s(Z,u)\operatorname{sgn}(u)\nonumber\\
 &\times\Big\{E(Z+au)\chi_{[\min(Z,Z+au),\max(Z,Z+au)]}(z)
 \nonumber\\
 &\hspace{13mm}+E(Z-au)\chi_{[\min(Z-au,Z),\max(Z-au,Z)]}(z)\Big\}.
 \label{eq:th_pressure_ch}
\end{align}
The indicator functions defined in
Eq.~\eqref{eq:th_indicator} describe the segments connecting
the molecular center to each charge site.
In the limit of a slowly varying electric field on the scale
of $\ell_s$, this contribution reduces to
$P_{\mathrm{ch}}(z)\simeq-E(z)P_s(z)$.

The ionic correlation contribution to the normal pressure is
obtained by deforming the Gaussian correlation functional
at fixed particle numbers \cite{BrandyshevBudkov2023Noether,BudkovBrandyshev2023},
yielding
\begin{align}
P_{\mathrm{cor}}(z)=\frac{k_{\mathrm B}T}{4\pi}\int_0^\infty dq\,q
\bigg(q+\lim_{\substack{z'\to z\\z'\neq z}}
\frac{\partial^2 g_q(z,z')}{\partial z\partial z'}
-q^2g_q(z,z)\bigg).
\label{eq:th_pressure_cor}
\end{align}
The coincidence limit is taken at distinct spatial points
to exclude the singular contact term. The expression is
regularized by subtracting the corresponding free-field
contribution and vanishes in the absence of free ions.

Using the Green-function equation, one obtains the identity
\begin{equation}
\frac{d}{dz}\bigg(\lim_{\substack{z'\to z\\z'\neq z}}
\frac{\partial^2 g_q(z,z')}{\partial z\partial z'}
-q^2g_q(z,z)\bigg)
=\kappa^2(z)\frac{dg_q(z,z)}{dz}.
\label{eq:th_spectral_balance}
\end{equation}
Combining Eqs.~\eqref{eq:th_pressure_cor}
and \eqref{eq:th_cor_mu_planar}, we obtain
\begin{equation}
 \frac{dP_{\mathrm{cor}}(z)}{dz}
 =n_+(z)\frac{d\mu_+^{\mathrm{cor}}(z)}{dz}
 +n_-(z)\frac{d\mu_-^{\mathrm{cor}}(z)}{dz}.
 \label{eq:th_cor_balance}
\end{equation}
The derivation of the ideal, Maxwell, charge-pair,
and correlation contributions is presented in
Appendix~\ref{app:normal_pressure}. Using the FMT stress
identity established in Ref.~\onlinecite{BudkovKalikin2026}
and the equilibrium equations, we obtain the condition
of local mechanical equilibrium,
\begin{equation}
 \frac{dP_N(z)}{dz}=0.
 \label{eq:th_mechanical_balance}
\end{equation}
Thus, the total normal pressure is spatially constant
in the regions where external wall forces vanish.

The equilibrium disjoining pressure is
\begin{equation}
 \Pi(H)=P_N-P_b
 =-\left(\frac{\partial (\Omega_{\mathrm{eq}}(H)/\mathcal A)}{\partial H}
 \right)_{T,\mu_+,\mu_-,\mu_s,\sigma}-P_b,
 \label{eq:th_disjoining}
\end{equation}
where $\Omega_{\mathrm{eq}}(H)$ is the equilibrium grand potential
confined solution and $P_b$ is the pressure
of the bulk reservoir at the same chemical potentials. The derivative is taken at fixed charge density on each
wall. A positive disjoining pressure corresponds to repulsion
between the walls. The thermodynamic expression provides
an independent numerical check of the mechanically calculated
normal pressure.

To relate the disjoining pressure to adsorption, we introduce
the excess grand potential per unit wall area,
$\omega(H)=\Omega_{\mathrm{eq}}(H)/\mathcal A+P_bH$.
The corresponding surface excesses are defined as
\begin{align}
 \Gamma_s&=\int_0^H dz\,(n_s(z)-n_s^b),\\
 \Gamma_\pm&=\int_0^H dz\,(n_\pm(z)-n_b).
 \label{eq:th_surface_excess}
\end{align}
Here $n_s^b$ is the bulk number density of zwitterions and
$n_b=n_+^b=n_-^b$ is the bulk number density of either
ionic species. The surface excesses refer to the full slit
per unit area of one wall.

At fixed temperature and surface charge density,
the global electroneutrality condition implies
$\Gamma_+-\Gamma_-=-2\sigma/e$.
Introducing the chemical potential of a neutral salt pair,
$\mu_{\mathrm{salt}}=\mu_++\mu_-$, and the salt surface
excess $\Gamma_{\mathrm{salt}}=\Gamma_-$, we define
$\widetilde{\omega}=\omega-2\sigma\mu_+/e$.
Its thermodynamic differential reads
\begin{equation}
 d\widetilde{\omega}=-\Pi\,dH-\Gamma_s\,d\mu_s
 -\Gamma_{\mathrm{salt}}\,d\mu_{\mathrm{salt}}.
\end{equation}
Equality of the mixed derivatives yields the Maxwell relation
\begin{equation}
 \left(\frac{\partial\Pi}{\partial\mu_s}\right)_{H,\mu_{\mathrm{salt}}}
 =\left(\frac{\partial\Gamma_s}{\partial H}\right)_{\mu_s,\mu_{\mathrm{salt}}}.
 \label{eq:th_maxwell}
\end{equation}
At fixed salt chemical potential, a positive derivative
of the osmolyte surface excess with respect to the pore
width implies a positive response of the disjoining
pressure to the osmolyte chemical potential, even when
the surface excess itself is negative.

\subsection{Bulk reference state}\label{sec:th_bulk}

In the homogeneous electroneutral reservoir,
$n_+^b=n_-^b=n_b$, the mean electric field vanishes,
and the zwitterionic orientations are isotropic.
The bulk weighted densities are
\begin{equation}
\begin{aligned}
 m_0^b&=\sum_{i\in\{+,-,s\}}n_i^b,&
 m_1^b&=\sum_{i\in\{+,-,s\}}R_i n_i^b,\\
 m_2^b&=4\pi\sum_{i\in\{+,-,s\}}R_i^2n_i^b,&
 m_3^b&=\frac{4\pi}{3}\sum_{i\in\{+,-,s\}}R_i^3n_i^b.
 \end{aligned}
 \label{eq:th_bulk_measures}
\end{equation}
The original Rosenfeld functional yields the
Percus-Yevick compressibility-route equation of state
for the hard-sphere mixture,
\begin{equation}
 \beta P_{\mathrm{HS}}^b
 =\frac{m_0^b}{1-m_3^b}
 +\frac{m_1^b m_2^b}{(1-m_3^b)^2}
 +\frac{(m_2^b)^3}{12\pi(1-m_3^b)^3}.
 \label{eq:th_bulk_hs}
\end{equation}
Here $P_{\mathrm{HS}}^b$ includes both the ideal and
excluded-volume contributions to the bulk pressure.

In the homogeneous limit, the ionic correlation functional
reduces to the Debye--H\"uckel expressions
\begin{align}
 \frac{\beta F_{\mathrm{cor}}^{\mathrm{ion},b}}{V}
 &=-\frac{\kappa_b^3}{12\pi},\\
 \beta\mu_\pm^{\mathrm{cor},b}&=-\frac{\ell_{\mathrm B}\kappa_b}{2},\\
 \beta P_{\mathrm{cor}}^b&=-\frac{\kappa_b^3}{24\pi},
 \label{eq:th_bulk_dh}
\end{align}
where $\kappa_b^2=8\pi\ell_{\mathrm B}n_b$ and $V$ is the
bulk volume. The resulting reservoir pressure is
\begin{equation}
 P_b=P_{\mathrm{HS}}^b-
 \frac{k_{\mathrm B}T\kappa_b^3}{24\pi}.
 \label{eq:th_bulk_pressure}
\end{equation}
The reservoir chemical potentials are determined from the
same bulk free-energy functional, ensuring thermodynamic
consistency between the confined solution and the reservoir.

Since the present correlation functional accounts only for
free ions, the bulk equation of state is independent of the
zwitterion dipole moment at fixed molecular diameters and
bulk composition. This limitation is particularly relevant
when comparing the thermodynamics of concentrated
zwitterion solutions with Monte Carlo simulations.

\section{Numerical methods}\label{sec:numerics}

Exploiting the symmetry of the planar slit, the equilibrium
problem is solved on half of the pore. The density profiles
are represented by continuous piecewise-linear functions
within the accessible regions, with mesh nodes placed at
the species-dependent contact planes. The FMT convolutions
are evaluated using analytical integrals of the weight
functions, while spatial and orientational integrations
are performed using Gaussian quadratures.

For a given set of density profiles, the electric field
and molecular orientations are determined through an inner
concave variational problem. The Green-function equation
is solved using transfer matrices on a refined spatial mesh
with piecewise-constant ionic screening parameters.
The wave-number integration includes an analytical correction
for the large-wave-number tail. The equilibrium density
profiles are obtained using a constrained Newton-Krylov
method, maintaining global electroneutrality.

The disjoining pressure is evaluated via the thermodynamic
route using central finite differences of the equilibrium
grand potential with respect to the pore width at fixed
temperature, surface charge density, and reservoir chemical
potentials. The equilibrium profiles are recalculated at both displaced wall separations.
An independent mechanical estimate is obtained from the
normal stress, Eq.~\eqref{eq:th_pressure_decomp}.
Details of the numerical implementation and convergence
tests are provided in the Supplementary Material.

\section{Results and discussion}\label{sec:results}

\subsection{Mechanical consistency}

\begin{figure}[ht]
    \centering
    \includegraphics[width=\linewidth]{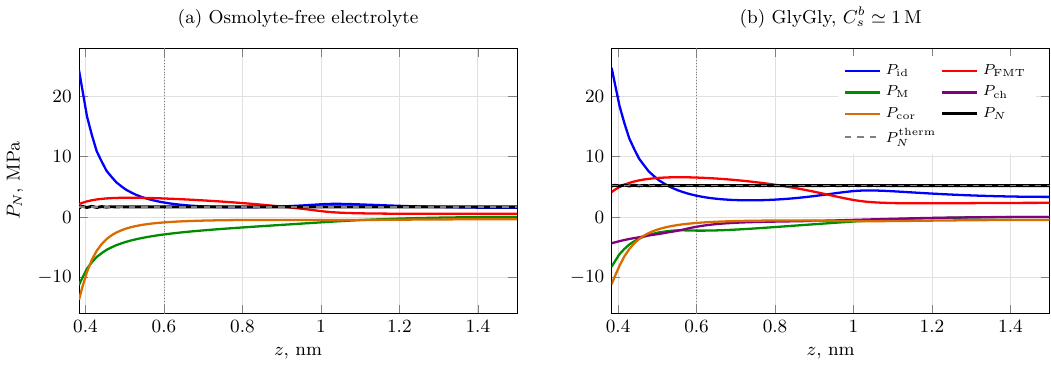}
    \caption{Spatial profiles of the contributions to the normal
    pressure for (a) the osmolyte-free electrolyte and
    (b) the solution containing GlyGly at a nominal reservoir
    concentration of $1$~M, the nominal reservoir salt concentration
is $0.01$~M.
    The pore width is $H=3$~nm and the surface charge density
    is $\sigma=-19.39$~$\mu$C/cm$^2$.
    The solid black lines denote the total normal pressure,
    and the dashed lines indicate the corresponding values
    obtained via the thermodynamic route.}
    \label{fig:normal_stress_profiles}
\end{figure}

Figure~\ref{fig:normal_stress_profiles} shows the spatial
variation of the individual contributions to the normal
pressure given by Eq.~\eqref{eq:th_pressure_decomp}.
Near the charged walls, counterion accumulation and molecular
packing enhance the positive ideal and FMT contributions,
which are partly compensated by the negative Maxwell and
electrostatic correlation contributions.
The finite separation of the zwitterionic charge sites
gives rise to an additional negative contribution in the
near-wall region. At the pore midplane, the Maxwell
contribution vanishes by symmetry, while the other
contributions can remain finite.

Despite the substantial spatial variations of the individual
contributions, their sum remains nearly constant in the
fluid interior, in agreement with
Eq.~\eqref{eq:th_mechanical_balance}.
For the pure electrolyte and the four osmolyte-containing systems (Gly, GlyGly, and their uncharged analogues)
examined at $H=3$~nm, the deviation of the local normal
pressure from the thermodynamic estimate
$P_N^{\mathrm{th}}=\Pi^{\mathrm{th}}+P_b$
is below $0.007$~MPa within the central region of the
half-pore ($0.6\leq z\leq1.5$~nm). Mechanical consistency was also verified at different pore
widths, surface charge densities, and reservoir osmolyte
concentrations. Further numerical tests are presented in
the Supplementary Material.

\subsection{Effect of ionic correlations on the disjoining pressure}

To assess the importance of ionic electrostatic correlations,
we compare the predictions of FMT with mean-field electrostatics
(FMT + MF) and those obtained with the ionic Green-functional
correction (FMT + Green). The reference benchmark in the Supplementary Material compares DFT results on the earlier $N=40$ grid (elements per half pore) with 27 Monte Carlo states. The subsequent calculations use refined numerical settings; the baseline settings and grid-convergence tests are given in the Supplementary Material.

Figures~\ref{fig:ionic_correlations}(a) and (b) show that
including ionic correlations substantially improves the
description of the disjoining pressure over the investigated
ranges of surface charge density and pore width.
For the pure electrolyte at $H=3$~nm and
$\sigma=-19.39$~$\mu$C/cm$^2$, the mechanically calculated
disjoining pressure decreases from $2.601$ to $1.636$~MPa
upon inclusion of ionic correlations, approaching the
Monte Carlo value of $1.643\pm0.019$~MPa.

\begin{figure}
    \centering
    \includegraphics[width=\linewidth]{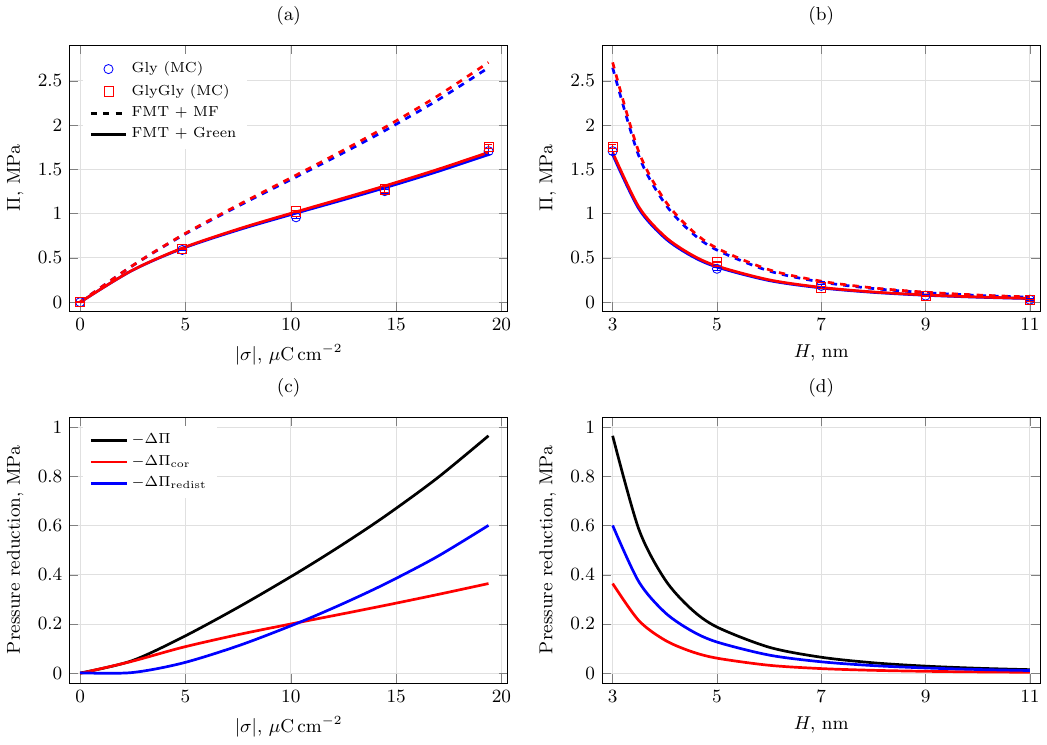}
    \caption{Effect of ionic electrostatic correlations on
    the disjoining pressure.
    (a,b) Comparison of FMT + MF and FMT + Green predictions
    with Monte Carlo results for Gly and GlyGly at a reservoir
    osmolyte concentration of approximately $0.1$~M.
    (c,d) Decomposition of the correlation-induced pressure
reduction for the pure electrolyte into the explicit
correlation contribution and the contribution associated
with ion redistribution.
The pore width in (a,c) is $3$~nm, and the surface
charge density in (b,d) is $-19.39$~$\mu$C/cm$^2$.
    The reservoir salt concentration is approximately
    $0.01$~M and the temperature is $298$~K.}
    \label{fig:ionic_correlations}
\end{figure}

\begin{figure}
    \centering
    \includegraphics[width=0.6\linewidth]{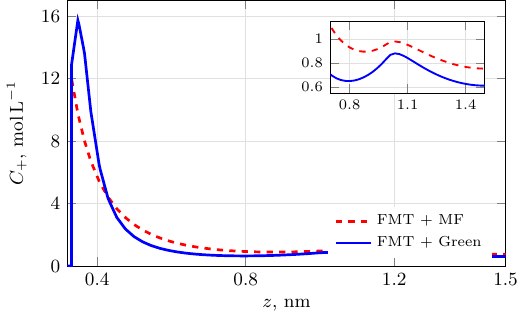}
    \caption{Counterion concentration profiles calculated
    using FMT + MF and FMT + Green for the pure electrolyte
    at $H=3$~nm, $\sigma=-19.39$~$\mu$C/cm$^2$, a reservoir
    salt concentration of $0.01$~M, and $T=298$~K.
    The inset shows the central region of the pore.}
    \label{fig:ionic_correlation_profiles}
\end{figure}

To separate the contributions to this pressure reduction, we
performed additional calculations for the pure electrolyte
at a fixed reservoir salt concentration of $0.01$~M.
As shown in Fig.~\ref{fig:ionic_correlation_profiles},
ionic correlations enhance the accumulation of counterions
near the charged walls and reduce their concentration
in the central region of the pore. This redistribution is
favored by the more negative correlation chemical potential
within the dense counterion layers.
At $\sigma=-19.39$~$\mu$C/cm$^2$, the maximum counterion
concentration increases from approximately $12.0$ to
$15.7$~M, whereas the midplane concentration decreases
from $0.754$ to $0.611$~M.
The pore-averaged counterion concentration remains
approximately $1.34$~M because global electroneutrality
fixes the difference between the total numbers of counterions
and coions, and the coion concentration is negligible.

At fixed reservoir composition, the change in the disjoining
pressure upon inclusion of ionic correlations can be expressed
in terms of the pressure contributions at the pore midplane,
where the mean electric field vanishes by symmetry:
\begin{equation}
 \Delta\Pi =
 \Pi_{\mathrm{Green}}-\Pi_{\mathrm{MF}}
 =\Delta\Pi_{\mathrm{redist}}+\Delta\Pi_{\mathrm{cor}}.
 \label{eq:res_ionic_correlation_decomp}
\end{equation}
Here $\Delta\Pi_{\mathrm{redist}}$ is the change in the ideal
and FMT pressure contributions resulting from the
redistribution of ions, and
\begin{equation}
 \Delta\Pi_{\mathrm{cor}} =
 P_{\mathrm{cor}}(H/2)-P_{\mathrm{cor}}^b
\end{equation}
is the explicit correlation contribution to the disjoining
pressure. For the pure-electrolyte reference state, these two
contributions are $-0.601$ and $-0.364$~MPa, respectively.
Thus, ion redistribution accounts for approximately $62\%$
of the pressure reduction.

Figures~\ref{fig:ionic_correlations}(c) and (d) show that
the magnitude of the correlation-induced pressure reduction
increases with the absolute surface charge density and
decreases with increasing pore width.
The relative contribution of ion redistribution increases
from approximately $28\%$ at
$|\sigma|=4.85$~$\mu$C/cm$^2$ to $62\%$ at
$|\sigma|=19.39$~$\mu$C/cm$^2$.
At the latter surface charge density, this contribution
increases further to approximately $75\%$ as the pore
width increases from $3$ to $11$~nm.
Thus, ionic correlations affect the mechanical response both directly and through changes in molecular packing.

\subsection{Osmolyte-induced pressure response and bulk thermodynamics}

The osmolyte-induced change in the disjoining pressure is
calculated relative to the osmolyte-free electrolyte at the
same surface charge density, pore width, and temperature:
\begin{equation}
 \Delta\Pi_s(C_s^b)=\Pi(H,\sigma,C_s^b,C_{\mathrm{salt}}^b)
 -\Pi(H,\sigma,0,C_{\mathrm{salt},0}^b),
 \label{eq:res_pressure_increment}
\end{equation}
where $C_{\mathrm{salt},0}^b$ is the reservoir salt concentration
of the reference electrolyte. For each state in the osmolyte concentration series, the measured reservoir concentrations of salt and osmolytes from the Monte Carlo simulations are used in the theoretical calculations. The reservoir chemical potentials are evaluated from the corresponding theoretical bulk free-energy functional.

\begin{figure}
    \centering
    \includegraphics[width=\linewidth]{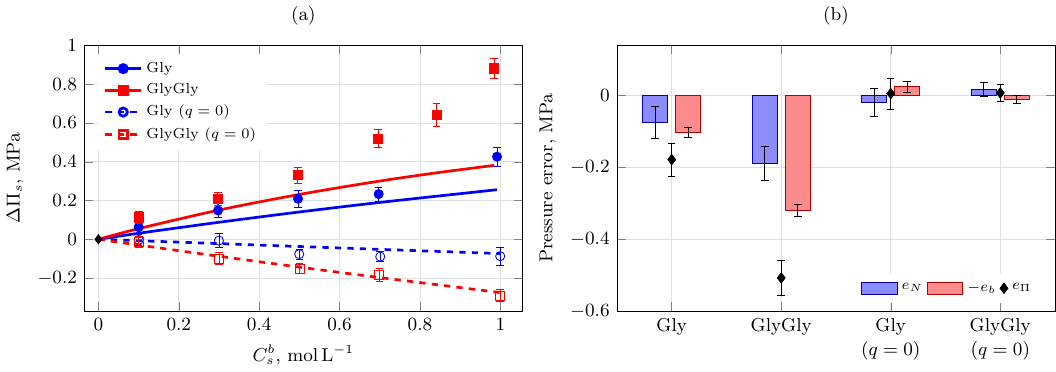}
    \caption{(a) Osmolyte-induced disjoining-pressure increment
    as a function of reservoir osmolyte concentration for charged
    Gly and GlyGly and their uncharged analogues at $H=3$~nm,
    $\sigma=-19.39$~$\mu$C/cm$^2$, and $T=298$~K.
    The nominal reservoir salt concentration is $0.01$~M.
    Symbols represent Monte Carlo results, while solid and dashed
    lines connect FMT + Green predictions for charged and uncharged
    osmolytes, respectively.
    (b) Contributions to the disjoining-pressure discrepancy at a
    nominal osmolyte concentration of $1$~M.
    Error bars represent Monte Carlo standard errors.}
    \label{fig:osmolyte_pressure_response}
\end{figure}

Figure~\ref{fig:osmolyte_pressure_response}(a) shows that the
theory captures the opposite pressure responses of charged
zwitterions and their uncharged analogues. At the highest
osmolyte concentrations, the FMT + Green predictions for
$\Delta\Pi_s$ are $0.256$ and $0.381$~MPa for Gly and GlyGly,
respectively, compared with the Monte Carlo values of $0.426$
and $0.881$~MPa. For the uncharged analogues, the absolute
deviations in $\Delta\Pi_s$ are below $0.040$~MPa over the
investigated concentration range.

To identify the origin of the discrepancies for charged
osmolytes, we decompose the error in the disjoining pressure
into contributions from the confined solution and the
reservoir:
\begin{equation}
 e_\Pi=\Pi^{\mathrm{DFT}}-\Pi^{\mathrm{MC}}=e_N-e_b,
 \label{eq:res_pressure_error_decomposition}
\end{equation}
where $e_N=P_N^{\mathrm{DFT}}-P_N^{\mathrm{MC}}$ and
$e_b=P_b^{\mathrm{DFT}}-P_b^{\mathrm{MC}}$.
As shown in Fig.~\ref{fig:osmolyte_pressure_response}(b),
the theory underestimates the normal pressure inside the pore
and overestimates the reservoir pressure for both charged
osmolytes at concentrations near $1$~M. Based on the reported
Monte Carlo pressures, the reservoir-pressure error accounts
for approximately $58\%$ and $63\%$ of the total discrepancy
in $\Pi$ for Gly and GlyGly, respectively.

The discrepancy in the reservoir pressure reflects a limitation
of the bulk equation of state, Eq.~\eqref{eq:th_bulk_pressure}.
In a homogeneous solution, the mean electrostatic field vanishes,
and the Green-functional correction accounts only for free-ion
fluctuations. Consequently, the bulk pressure predicted by the
present theory is independent of the osmolyte dipole moment at
fixed molecular diameter and reservoir composition.

\begin{figure}
    \centering
    \includegraphics[width=\linewidth]{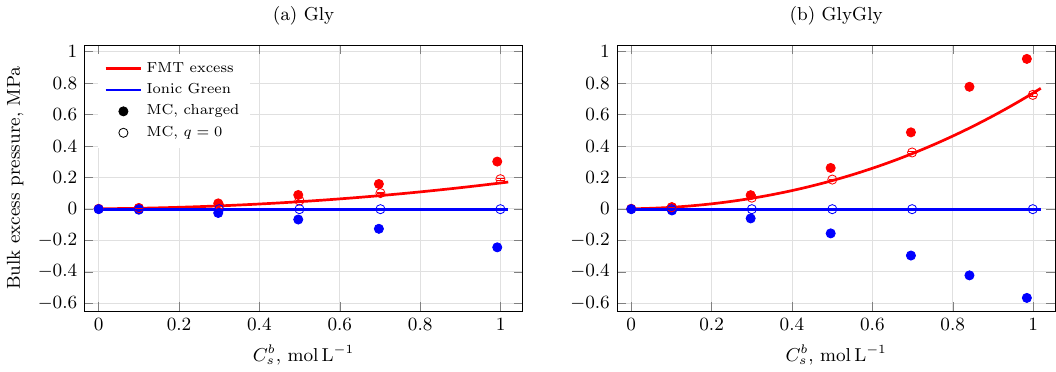}
    \caption{Hard-core (red) and electrostatic (blue) contributions
    to the bulk excess pressure for solutions containing (a) Gly
    and (b) GlyGly at $T=298$~K. Filled and open symbols represent
    Monte Carlo results for charged osmolytes and their uncharged
    analogues, respectively. Solid lines represent the corresponding
    FMT and ionic Green-functional contributions evaluated at a
    reservoir salt concentration of $0.01$~M. Error bars indicate
    Monte Carlo standard errors.}
    \label{fig:osmolyte_bulk_pressure}
\end{figure}

Figure~\ref{fig:osmolyte_bulk_pressure} shows that the negative
Monte Carlo electrostatic contribution to the bulk pressure
increases in magnitude with zwitterion concentration, accompanied
by an enhancement of the positive hard-core contribution.
For GlyGly near $1$~M, the electrostatic contribution reaches
$-0.566$~MPa, whereas the ionic Green-functional contribution
is approximately $-0.002$~MPa. This discrepancy is partially
compensated by an underestimation of the hard-core pressure
($0.709$~MPa in DFT compared with $0.954$~MPa in MC).
For the uncharged analogues, both contributions are described
more accurately.

The bulk results therefore motivate extending the correlation
functional to account for ion--dipole and dipole--dipole
correlations. The remaining discrepancy in the normal pressure
inside the pore can be further examined through the structure
of the confined solution.

\subsection{Structure of the confined solution}

To characterize the partitioning of osmolytes between
the confined solution and the bulk reservoir, we introduce
the partition coefficient
\begin{equation}
 K_s=\frac{1}{Hn_s^b}\int_0^H dz\,n_s(z).
 \label{eq:res_partition}
\end{equation}
The integral extends over the full geometric width of the
pore. For a uniform osmolyte density equal to the reservoir
density in the region accessible to molecular centers,
$K_s=1-d_s/H$, where $d_s$ is the molecular diameter.
For all 26 osmolyte-containing states in the reference benchmark (24 with charged walls), the predicted and simulated partition coefficients are below unity, indicating overall depletion relative to the full pore volume. In sufficiently wide pores, however, some values exceed the geometrical reference $1-d_s/H$, indicating enrichment relative to the volume accessible to molecular centers. The root-mean-square deviation of the FMT + Green predictions from the Monte Carlo values for the 26 states is $0.024$ (the earlier $N=40$ series).

\begin{figure}
    \centering
    \includegraphics[width=\linewidth]{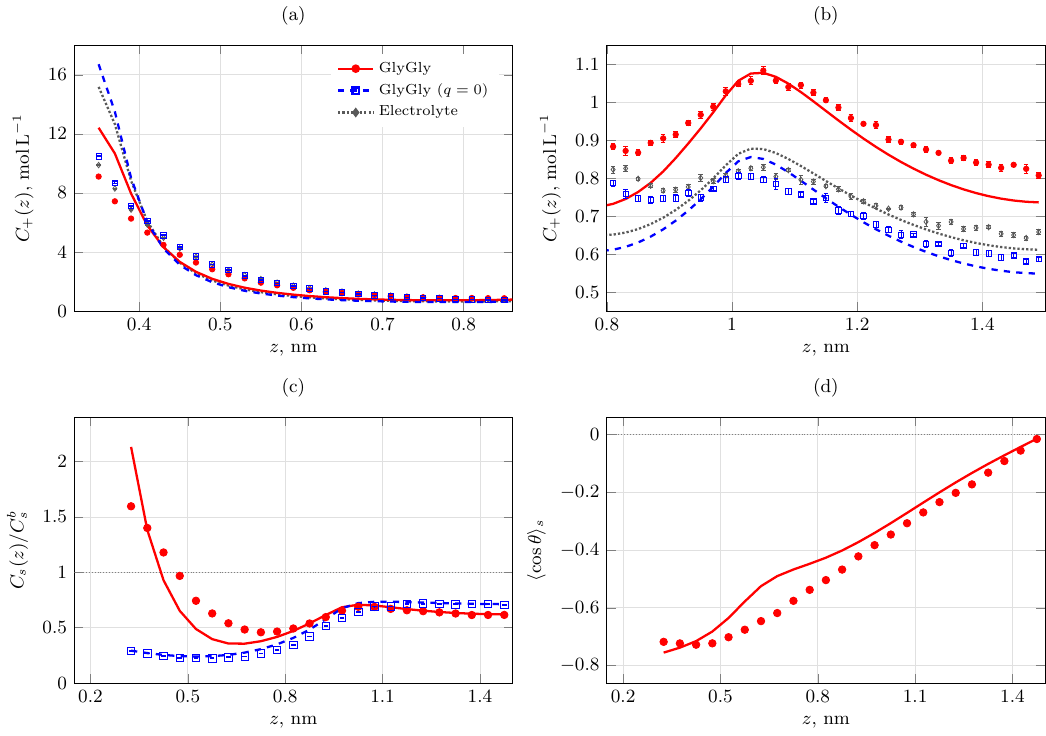}
    \caption{Counterion concentration profiles in the near-wall
    (a) and central (b) regions of the pore, normalized osmolyte
    concentration profiles (c), and the orientational moment of
    GlyGly (d). The results are shown for GlyGly and its uncharged
    analogue at a nominal reservoir osmolyte concentration of
    $1$~M, $H=3$~nm, $\sigma=-19.39$~$\mu$C/cm$^2$, and
    $T=298$~K. The nominal reservoir salt concentration is $0.01$~M. Solid and dashed lines correspond to the bin-averaged
    FMT + Green predictions for charged and uncharged osmolytes,
    respectively. Dotted gray lines in (a,b) represent the
    osmolyte-free electrolyte. Symbols and error bars denote
    Monte Carlo histogram values and their standard errors.}
    \label{fig:structure_MC_profiles}
\end{figure}

Figure~\ref{fig:structure_MC_profiles} compares the local
structure of the confined solution containing GlyGly and its
uncharged analogue at a nominal bulk osmolyte concentration of $1$~M.
The theoretical density profiles are averaged over the same
spatial bins as the Monte Carlo histograms, excluding bins
that intersect the hard-wall contact planes. The orientational
averages are weighted by the local osmolyte density. The
corresponding profiles for Gly are presented in the
Supplementary Material.

Both approaches predict near-wall enrichment of GlyGly
despite its overall depletion from the pore
[Fig.~\ref{fig:structure_MC_profiles}(c)]. The normalized
concentration profile of the uncharged analogue remains
below unity throughout the pore. The negative orientational
moment in Fig.~\ref{fig:structure_MC_profiles}(d) indicates
that the positive molecular poles preferentially point towards
the negatively charged wall, with the wall normal directed
into the pore.

Panels (a) and (b) of Fig.~\ref{fig:structure_MC_profiles} show that
near-wall accumulation of GlyGly is accompanied by a reduction
of the first counterion density peak and an increase in the
counterion concentration in the central region of the pore.
The counterion concentration in the bin nearest the midplane
increases from $0.612$ to $0.736$~M upon addition of GlyGly
in theory, compared with an increase from $0.658$ to $0.807$~M
in Monte Carlo simulations. The uncharged analogue slightly
reduces the central counterion concentration. These trends
reflect the interplay of electrostatic adsorption and molecular
packing in determining the distribution of counterions.

The location of the first GlyGly density maximum is well
reproduced, although its amplitude is overestimated by
FMT + Green [Fig.~\ref{fig:structure_MC_profiles}(c)].
The maximum bin-averaged concentration is $2.100$~M,
compared with $1.571$~M in Monte Carlo simulations.
The density profile of the uncharged analogue is reproduced
more accurately. The first counterion density peak is also
systematically overestimated, including also the case of the osmolyte-free
electrolyte. These discrepancies in the local density profiles
reveal limitations of the present description of the electric
double layer.

\begin{figure}
    \centering
    \includegraphics[width=\linewidth]{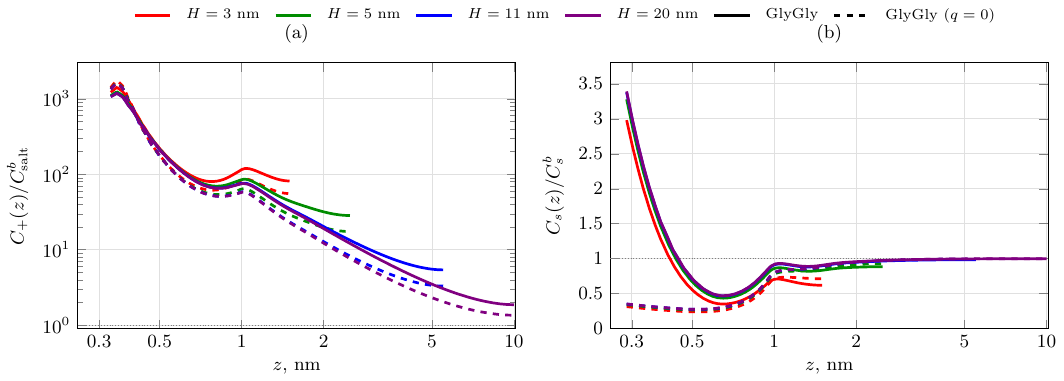}
    \caption{Effect of pore width on the normalized concentration
    profiles of (a) counterions and (b) osmolytes for solutions
    containing GlyGly and its uncharged analogue at a nominal
    reservoir osmolyte concentration of $1$~M,
    $\sigma=-19.39$~$\mu$C/cm$^2$, and $T=298$~K.
    The nominal reservoir salt concentration is $0.01$~M.
    Solid and dashed lines represent FMT + Green predictions for
    charged and uncharged osmolytes, respectively. Each profile
    extends from the particle contact plane to the pore midplane.
    The horizontal dotted lines indicate the reservoir concentrations.
    The distance from the wall is shown on a logarithmic scale
    in both panels.}
    \label{fig:structure_width_profiles}
\end{figure}

To investigate the effect of confinement on the spatial
organization of the solution, we extended the theoretical
calculations to wider pores. Figure~\ref{fig:structure_width_profiles}
shows the predictions for GlyGly and its uncharged analogue
at $H=3$, $5$, $11$, and $20$~nm.

The osmolyte and ionic concentrations recover their bulk
values on different spatial scales. For charged GlyGly at
$H=11$~nm, the midplane osmolyte concentration reaches
approximately $98.5\%$ of its reservoir value, while the
counterion concentration remains $5.4$ times its reservoir
value. Even at $H=20$~nm, the calculated midplane counterion
and coion concentrations are approximately $1.86$ and $0.55$
times their respective reservoir values. The persistence of
ionic inhomogeneity is associated with the high surface charge
density and low reservoir salt concentration.

Additional calculations at identical reservoir compositions
show that switching off the GlyGly charge sites reduces the
ratio of the midplane counterion concentration to its reservoir
value from $5.40$ to $3.58$ at $H=11$~nm, and from $1.86$
to $1.41$ at $H=20$~nm. The molecular charges thus also
influence the ionic distributions over distances considerably
larger than the molecular diameter.

The near-wall orientational order of the zwitterions depends
only weakly on pore width. The partition coefficient increases
with pore width as the osmolyte concentration in the pore center
approaches its reservoir value. Similar structural trends are
predicted at a reservoir osmolyte concentration of
$0.1$~M, with weaker counterion redistribution. The corresponding
additional concentration profiles, width-dependent orientational
moments, and partition coefficients are presented in the
Supplementary Material.

\subsection{Mechanical contributions to the osmolyte-induced pressure response}

To identify the mechanical contributions to the osmolyte-induced
pressure response, we decompose the disjoining-pressure
increment defined in Eq.~\eqref{eq:res_pressure_increment}
using the individual contributions to the normal pressure
in Eq.~\eqref{eq:th_pressure_decomp}:
\begin{equation}
 \Delta\Pi_s={}
 \Delta\Pi_{\mathrm{id,ion}}
 +\Delta\Pi_{\mathrm{id,s}}
 +\Delta\Pi_{\mathrm{FMT}}
 +\Delta\Pi_{\mathrm{M}}
 +\Delta\Pi_{\mathrm{ch}}
 +\Delta\Pi_{\mathrm{cor}},
 \label{eq:res_mechanical_increment}
\end{equation}
where the ideal contribution is separated into the
translational contributions of ions and osmolytes.
Each local pressure contribution is averaged over the
central region of the pore, $0.6~\mathrm{nm}\leq z\leq
H-0.6~\mathrm{nm}$, corresponding to the region used in
the Monte Carlo pressure calculations. For each contribution,
the corresponding reservoir pressure is subtracted before
evaluating its increment relative to the osmolyte-free
electrolyte at the same pore width and surface charge density.
The total normal pressure is spatially constant at mechanical
equilibrium, whereas the individual contributions depend on
the averaging region and the adopted stress representation.

For comparison with the Monte Carlo electrostatic
contribution, we introduce
\begin{equation}
 \Delta\Pi_{\mathrm{el}}=
 \Delta\Pi_{\mathrm{M}}+
 \Delta\Pi_{\mathrm{ch}}+
 \Delta\Pi_{\mathrm{cor}}.
 \label{eq:res_electrostatic_increment}
\end{equation}
The FMT contribution is compared with the hard-core
contribution obtained from Monte Carlo simulations. This
grouping facilitates comparison between the microscopic
force contributions and the stress derived from the
approximate free-energy functional.

\begin{figure}
    \centering
    \includegraphics[width=\linewidth]{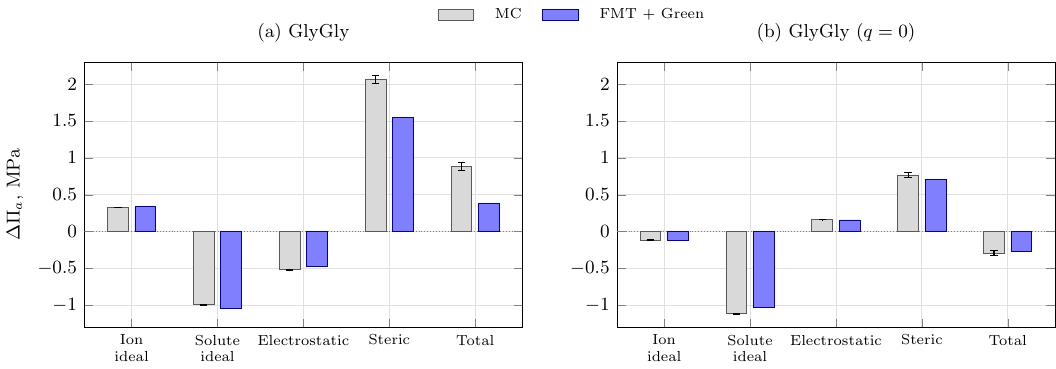}
    \caption{Contributions to the osmolyte-induced disjoining-pressure
    increment for (a) GlyGly and (b) its uncharged analogue at
    $H=3$~nm, $\sigma=-19.39$~$\mu$C/cm$^2$, $T=298$~K,
    and a nominal reservoir osmolyte concentration of $1$~M.
    The nominal reservoir salt concentration is $0.01$~M.
    The theoretical electrostatic contribution includes the Maxwell,
    finite-charge-pair, and ionic correlation terms. The steric
    contribution corresponds to the theoretical FMT excess stress and the hard-core contribution in Monte Carlo simulations.
    Error bars indicate Monte Carlo standard errors.}
    \label{fig:mechanical_response}
\end{figure}

Figure~\ref{fig:mechanical_response} compares the mechanical
contributions for GlyGly and its uncharged analogue.
Both approaches identify the enhancement of the steric
contribution as the dominant positive contribution to the
pressure increment for charged GlyGly. Redistribution of
counterions towards the pore center also enhances their
ideal pressure contribution. The ideal osmolyte contribution
is negative because their concentration in the central region
is lower than in the reservoir. The total electrostatic
contribution to the pressure increment is also negative.

For the uncharged analogue, the enhancement of the steric
contribution is substantially weaker and the ideal counterion
contribution becomes negative. The positive steric and
ionic electrostatic contributions are insufficient to
compensate for the decrease in the ideal pressure, resulting
in a negative disjoining-pressure increment.

Decomposition of the theoretical electrostatic contribution
reveals that the Maxwell contribution to the pressure increment
is positive for both charged osmolytes. For GlyGly near $1$~M,
the Maxwell, finite-charge-pair, and ionic correlation
contributions are $+0.102$, $-0.449$, and $-0.124$~MPa,
respectively. The finite-charge-pair term provides the largest
negative contribution to the electrostatic pressure increment.

For concentrated GlyGly solutions, the largest discrepancy
in the mechanical decomposition is associated with the steric
contribution. The theory predicts $\Delta\Pi_{\mathrm{FMT}}
=1.548$~MPa, compared with the Monte Carlo hard-core
increment of $2.062$~MPa. The difference of $-0.514$~MPa
is close in magnitude to the total pressure-increment error
of $-0.500$~MPa.

The decomposition of the normal and reservoir pressures clarifies the origin of this discrepancy. For charged GlyGly
near $1$~M, the errors (theory minus MC) in the electrostatic
increments of the pore and reservoir pressures are $+0.611$
and $+0.565$~MPa, respectively. Their difference gives a
much smaller discrepancy of $+0.046$~MPa in the electrostatic
disjoining-pressure increment. The negative errors in the
steric increments of the pore and reservoir pressures
($-0.759$ and $-0.245$~MPa, respectively) also partially
compensate. Since the electrostatic interactions affect the
spatial organization of the solution, deficiencies in the
correlation functional can also influence the steric pressure
contribution through the equilibrium density profiles. The corresponding results for Gly and the concentration
and pore-width dependences of the individual pressure
contributions are presented in the Supplementary Material.

\subsection{Osmolyte adsorption and thermodynamic pressure response}

\begin{figure}
    \centering
    \includegraphics[width=1\linewidth]{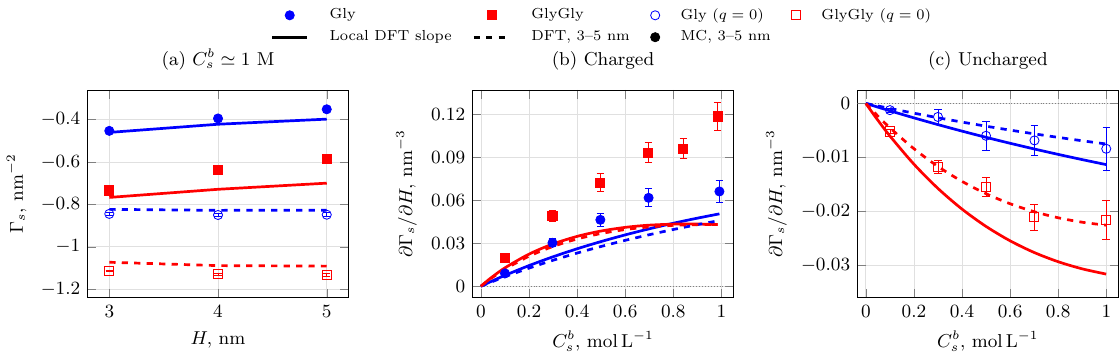}
    \caption{(a) Osmolyte surface excess as a function of pore
width at a nominal reservoir osmolyte concentration of $1$~M.
Solid and dashed lines denote FMT + Green results for charged
and uncharged osmolytes, respectively, and symbols denote
Monte Carlo (MC) results. (b,c) Concentration dependence of
the derivative of the surface excess with respect to pore
width at $H=3$~nm for charged and uncharged osmolytes,
respectively. Solid lines show the local derivatives obtained
from FMT + Green using central finite differences with a step
of $0.03$~nm. Dashed lines and symbols show the corresponding
estimates obtained from FMT + Green and MC using a second-order
forward finite difference based on $H=3$, $4$, and $5$~nm.
All results correspond to $\sigma=-19.39$~$\mu$C/cm$^2$.
Error bars represent MC standard errors.}
    \label{fig:adsorption}
\end{figure}

The adsorption Maxwell relation, Eq.~\eqref{eq:th_maxwell},
connects the pressure response to the partitioning of osmolytes
between the pore and the reservoir. Using the partition
coefficient defined in Eq.~\eqref{eq:res_partition}, we have
$\Gamma_s=Hn_s^b(K_s-1)$ and, at fixed reservoir chemical
potentials and surface charge density,
\begin{equation}
 \frac{\partial\Gamma_s}{\partial H}
 = n_s^b\left(K_s-1+H\frac{\partial K_s}{\partial H}\right).
 \label{eq:res_partition_derivative}
\end{equation}
Since $K_s<1$ for all four osmolyte models, $\Gamma_s$ is
negative. Figure~\ref{fig:adsorption}(a) shows that the
surface excess increases with pore width for charged
zwitterions and depends only weakly on pore width for their
uncharged analogues. Thus, for the charged osmolytes, the
increase in the partition coefficient with pore width is
sufficient to give a positive adsorption derivative. The
osmolyte-induced pressure enhancement is therefore compatible
with overall depletion of osmolytes from the pore.

To compare the adsorption derivatives at $H=3$~nm, we
calculated equilibrium density profiles at fixed reservoir
composition using closely spaced pore widths and also applied
the three-width finite-difference scheme used in the MC study
[Figs.~\ref{fig:adsorption}(b) and (c)]. The theory reproduces
the opposite signs of the adsorption derivatives for charged
and uncharged osmolytes. For the uncharged analogues, the
finite-difference estimates agree closely with the MC results.
The local theoretical derivatives are more negative, particularly for
GlyGly ($q=0$), illustrating the sensitivity of the estimates
to the pore-width discretization.

A pronounced discrepancy is observed for charged GlyGly.
Although the surface excess at $H=3$~nm is reasonably well
reproduced, its increase with pore width is underestimated.
The theoretical adsorption derivative levels off at concentrations
above approximately $0.7$~M, whereas the simulation estimates continue to increase. At $1$~M, the derivatives obtained using the
same three-width scheme are $0.0430$ and $0.1185$~nm$^{-3}$
for theory and MC, respectively. According to
Eq.~\eqref{eq:th_maxwell}, this difference is consistent with
the underestimated sensitivity of the disjoining pressure to
the osmolyte chemical potential in concentrated GlyGly
solutions.

To relate the adsorption derivatives to the finite pressure
increments, we integrate the differential of the disjoining
pressure at fixed $H$, $T$, and $\sigma$ along the path
$\mathcal C$ defined by the MC reservoir compositions:
\begin{equation}
 \Delta\Pi_s=\int_{\mathcal C}\left(
 \frac{\partial\Gamma_s}{\partial H}\,d\mu_s
 +\frac{\partial\Gamma_{\mathrm{salt}}}{\partial H}\,d\mu_{\mathrm{salt}}
 \right).
 \label{eq:res_maxwell_integral}
\end{equation}
The salt chemical potential varies along this path. For
GlyGly at $1$~M, the osmolyte and salt terms contribute
$0.412$ and $-0.031$~MPa, respectively. The resulting pressure
increments agree with those calculated directly from the
equilibrium grand potential within $1.2\times10^{-4}$~MPa
for all compositions used in the comparison with MC.

The accuracy of the integral depends on the pore-width
resolution. For GlyGly ($q=0$) near $1$~M, the theoretical integral
obtained using the three-width scheme and coarse quadrature
is $-0.212$~MPa, compared with $-0.275$~MPa from the direct
calculation. Finite-difference and quadrature errors may therefore
contribute to differences between the two routes to the
disjoining pressure in MC.
The Supplementary Material presents the Monte Carlo surface excess at $0.1$~M and $1$~M, the comparison of integrated and direct pressure increments, and the separate osmolyte and salt contributions to the integral.

\subsection{Limitations of the present approach}

The principal limitation of the present approach is the
mean-field treatment of electrostatic interactions involving
zwitterions. The Green-function operator accounts only for
ionic charge fluctuations, thereby neglecting ion--dipole
and dipole--dipole correlations. In homogeneous solutions,
this approximation yields identical equations of state for
charged and uncharged osmolytes of the same diameter at fixed
composition. The discrepancies in the reservoir pressure
and the pore-width dependence of the GlyGly surface excess
motivate an extension of the correlation functional to
include the nonlocal charge response of zwitterionic molecules
in both homogeneous and confined solutions.

The description of ionic correlations is also subject to
the Gaussian approximation and the local approximation for
the ionic susceptibility entering the Green-function operator.
Incorporating the nonlocal density response associated with
the second functional derivatives of the FMT free energy
would provide a route towards a more consistent treatment
of the coupling between steric and electrostatic correlations.

The microscopic models employed in the present theory and MC differ in
the representation of surface charges and the steric
constraints associated with molecular charge sites.
These differences may contribute to the discrepancies
in the near-wall density and orientational profiles.
Comparisons based on identical microscopic Hamiltonians
would help establish the accuracy of the proposed
free-energy functional.

\section{Conclusions}\label{sec:conclusions}

We have developed a thermomechanical density functional theory
for electrolytes containing finite-size zwitterions confined
between charged planar walls. The theory combines Rosenfeld's
fundamental measure functional, mean-field coupling
of molecular charge sites to the electrostatic potential, and a
regularized Green-function functional for ionic correlations.
The resulting normal stress satisfies local mechanical balance
in the fluid interior, and the corresponding disjoining pressure
agrees with the thermodynamic estimate.

Including ionic correlations substantially improves the calculated
disjoining pressure. For the reference electrolyte at $H=3$~nm
and $\sigma=-19.39$~$\mu$C/cm$^2$, approximately $62\%$ of
the correlation-induced pressure reduction arises from
counterion redistribution and the associated changes in the
ideal and excluded-volume contributions. The theory captures
the opposite pressure responses of zwitterions and their uncharged
analogues and reproduces the coexistence of near-wall zwitterion
adsorption with overall osmolyte depletion from the pore, although
the near-wall density maxima are overestimated. The enhancement
of the steric contribution is the dominant positive contribution
to the pressure increment upon addition of zwitterions, in agreement
with the companion Monte Carlo simulations. The adsorption Maxwell
relation further connects the pressure response to the pore-width
dependence of osmolyte partitioning. Within the theory, integrating
the local adsorption derivatives along the reservoir-composition
paths reproduces the pressure increments obtained directly from
the grand potential.

The theory reproduces the pressure increments for uncharged
analogues with absolute deviations below $0.040$~MPa over the
investigated concentration series. For concentrated charged
osmolytes, the predicted enhancement is underestimated,
particularly for GlyGly. At concentrations of $1$~M, the
overestimation of the reservoir pressure accounts for more than
half of the discrepancy in the disjoining pressure for both
charged osmolytes. For GlyGly, the relatively small error in the
electrostatic pressure increment reflects a compensation of
substantial errors in the confined solution and reservoir.
The underestimated steric enhancement in the pore and the weak
theoretical pore-width dependence of the GlyGly surface excess
reveal further limitations of the confined solution description.
These results motivate an extension of the correlation functional
to include the nonlocal charge response of zwitterionic molecules
and the hard-sphere density response, with the aim of improving
the thermodynamics and structure of both homogeneous and confined
electrolyte solutions.

\section*{Data Availability}
The Monte Carlo simulation procedures are described in the companion study.\cite{Semenchuk2026} The numerical DFT methods, convergence tests, and reference benchmark values are provided in the Supplementary Material.

\section*{Acknowledgments}
NK, VV and AS thank the Russian Science Foundation (Grant No. 26-71-00117) for financial support. Numerical calculations were made using computational resources of HPC facilities at NRU HSE.

\appendix
\section{Derivation of the normal pressure}\label{app:normal_pressure}

We derive the ideal, mean electrostatic, and ionic correlation
contributions to the normal pressure, Eq.~\eqref{eq:th_pressure_decomp}.
The FMT contribution, Eq.~\eqref{eq:th_pressure_fmt}, follows from
the deformation of the Rosenfeld weighted-density functional
\cite{BudkovKalikin2026}.

\subsection{Ideal and Maxwell contributions}\label{app:ideal_field}

Consider an infinitesimal deformation $z\mapsto z+\xi(z)$, where
$\xi(z)$ is smooth and has compact support in a region free of
external wall forces.
The variation of the grand potential defines the normal pressure:
\begin{equation}
 \frac{\delta\Omega}{\mathcal A}=-\int_0^H dz\,P_N(z)\xi'(z).
 \label{eq:app_pressure_definition}
\end{equation}
Conservation of particle numbers gives
\begin{align}
 n_i^{\xi}(z+\xi(z))&=\frac{n_i(z)}{1+\xi'(z)},\\
 f_s^{\xi}(Z+\xi(Z),u)&=\frac{f_s(Z,u)}{1+\xi'(Z)}.
 \label{eq:app_density_transport}
\end{align}
The deformation translates each rigid zwitterion at fixed
molecular orientation $u$. Substitution into Eq.~\eqref{eq:th_ideal}
gives the first-order variation of the ideal free energy,
\begin{equation}
 \frac{\delta F_{\mathrm{id}}}{\mathcal A}
 =-k_{\mathrm B}T\int_0^H dz\,\xi'(z)
 [n_+(z)+n_-(z)+n_s(z)],
 \label{eq:app_ideal_variation}
\end{equation}
and hence $P_{\mathrm{id}}=k_{\mathrm B}T(n_++n_-+n_s)$.

The mean electrostatic contribution is obtained from the
stationary functional, Eq.~\eqref{eq:th_concave_field}.
Under the deformation, the potential is transported according
to $\psi^\xi(z+\xi(z))=\psi(z)$. The gradient term becomes
\begin{equation}
 -\frac{\varepsilon}{2}\int_0^H dz\,
 \frac{[\psi'(z)]^2}{1+\xi'(z)}.
 \label{eq:app_field_deformation}
\end{equation}
Its first variation reads
\begin{equation}
 \frac{\delta\mathcal J_{\mathrm{el}}^{\mathrm{field}}}{\mathcal A}
 =\frac{\varepsilon}{2}\int_0^H dz\,\xi'(z)E^2(z),
 \label{eq:app_field_variation}
\end{equation}
which gives the Maxwell pressure $P_{\mathrm M}=-\varepsilon E^2/2$.
The ionic and fixed surface charge terms are invariant under
this coordinate transformation. The displaced zwitterionic charge
sites yield the additional contribution derived below.

\subsection{Force transmission in a rigid charge pair}\label{app:pair_transfer}

For a zwitterion centered at $Z$, both charge sites at $Z\pm au$
are displaced by $\xi(Z)$, maintaining their separation.
Defining $E_\pm=E(Z\pm au)$, the variation of the electrostatic
source term in Eq.~\eqref{eq:th_concave_field} is
\begin{align}
 \frac{\delta\mathcal J_{\mathrm{el}}^{\mathrm{ch}}}{\mathcal A}
 ={}&\frac{e}{2}\int_0^H dZ\int_{-1}^{1}du\, f_s(Z,u)
 \nonumber\\
 &\times\left\{E_+[\xi(Z+au)-\xi(Z)]
 +E_-[\xi(Z)-\xi(Z-au)]\right\}.
 \label{eq:app_charge_deformation}
\end{align}
Using
\begin{equation}
 \xi(Z\pm au)-\xi(Z)=\pm au\int_0^1 d\lambda\,
 \xi'(Z\pm\lambda au)
\end{equation}
and comparing with Eq.~\eqref{eq:app_pressure_definition},
we obtain
\begin{align}
 P_{\mathrm{ch}}(z)={}&-\frac{ea}{2}\int_0^H dZ
 \int_{-1}^{1}du\,u f_s(Z,u)\int_0^1d\lambda\nonumber\\
 &\times\left[E_+\delta(z-Z-\lambda au)
 +E_-\delta(z-Z+\lambda au)\right].
 \label{eq:app_chord_delta}
\end{align}
For $u\ne0$,
\begin{equation}
 au\int_0^1d\lambda\,\delta(z-Z-\lambda au)
 =\operatorname{sgn}(u)
 \chi_{[\min(Z,Z+au),\max(Z,Z+au)]}(z).
 \label{eq:app_chord_indicator}
\end{equation}
Using this identity for both segments gives the interval
representation in Eq.~\eqref{eq:th_pressure_ch}.

The electrostatic force density acting on the zwitterion centers is
\begin{equation}
 b_s(z)=\frac{e}{2}\int_{-1}^{1}du\,f_s(z,u)
 [E(z+au)-E(z-au)].
 \label{eq:app_center_force}
\end{equation}
Differentiating Eq.~\eqref{eq:app_chord_delta} with respect to $z$
and using the charge density in Eq.~\eqref{eq:th_charge_density}
yields the force-transfer identity
\begin{equation}
 \frac{dP_{\mathrm{ch}}(z)}{dz}=\rho_s(z)E(z)-b_s(z).
 \label{eq:app_chord_balance}
\end{equation}

\subsection{Ionic correlation contribution}\label{app:green_stress}

The correlation pressure follows from the deformation of the
Gaussian electrostatic functional\cite{BrandyshevBudkov2023Noether,
BudkovBrandyshev2023,BudkovBrandyshevErratum2024}.
For a lateral Fourier mode $\mathbf q$, $q>0$, the quadratic form
after elimination of the ion-free exterior is
\begin{align}
 \mathcal H_{\mathbf q}[\varphi]={}&\frac{\varepsilon}{2}
 \int_0^H dz\,\left\{\varphi_{\mathbf q}'(z)
 \varphi_{-\mathbf q}'(z)\right.\nonumber\\
 &\qquad\left.+[q^2+\kappa^2(z)]\varphi_{\mathbf q}(z)
 \varphi_{-\mathbf q}(z)\right\}\nonumber\\
 &+\frac{\varepsilon q}{2}\left[\varphi_{\mathbf q}(0)\varphi_{-\mathbf q}(0)
 +\varphi_{\mathbf q}(H)\varphi_{-\mathbf q}(H)\right].
 \label{eq:app_gaussian_action}
\end{align}
The boundary terms result from the decaying exterior solutions and
yield the Robin conditions in Eq.~\eqref{eq:th_robin}.
With the Fourier convention of Eq.~\eqref{eq:th_green_fourier},
the spectral covariance is
\begin{align}
 \langle\varphi_{\mathbf q}(z)\varphi_{\mathbf q'}(z')\rangle
 ={}&(2\pi)^2\delta^{(2)}(\mathbf q+\mathbf q')\nonumber\\
 &\times\frac{k_{\mathrm B}T}{\varepsilon}g_q(z,z').
 \label{eq:app_gaussian_covariance}
\end{align}

Since the deformation conserves the number of free ions,
\begin{equation}
 [1+\xi'(z)]\kappa_\xi^2(z+\xi(z))=\kappa^2(z).
 \label{eq:app_kappa_transport}
\end{equation}
The variation of the screening term is canceled by the
Jacobian of the volume element, and the boundary terms are
unchanged for the interior deformation. The remaining variation is
\begin{align}
 \delta\mathcal H_{\mathbf q}={}&\frac{\varepsilon}{2}
 \int_0^H dz\,\xi'(z)\big[q^2\varphi_{\mathbf q}(z)
 \varphi_{-\mathbf q}(z)\nonumber\\
 &-\varphi_{\mathbf q}'(z)\varphi_{-\mathbf q}'(z)\big].
 \label{eq:app_gaussian_variation}
\end{align}
The linear subtraction in Eq.~\eqref{eq:th_determinant} is also
invariant because the free Green-function diagonal is spatially
constant and $\int_0^H dz\,\kappa^2(z)$ is conserved.

Averaging Eq.~\eqref{eq:app_gaussian_variation} and subtracting
the reference-field contribution gives
\begin{align}
 P_{\mathrm{cor}}(z)={}&\frac{k_{\mathrm B}T}{2}
 \int\frac{d^2q}{(2\pi)^2}
 \Bigg\{\lim_{\substack{z'\to z\\z'\neq z}}
 \frac{\partial^2}{\partial z\partial z'}
 [g_q(z,z')-g_q^{(0)}(z,z')]\nonumber\\
 &-q^2[g_q(z,z)-g_q^{(0)}(z,z)]\Bigg\}.
 \label{eq:app_cor_stress_2d}
\end{align}
The screened and reference terms are combined prior to
wave-number integration. From the free-space Green function,
\begin{equation}
 g_q^{(0)}(z,z)=\frac{1}{2q},\qquad
 \lim_{\substack{z'\to z\\z'\neq z}}
 \frac{\partial^2g_q^{(0)}(z,z')}{\partial z\partial z'}
 =-\frac{q}{2}.
 \label{eq:app_free_mode}
\end{equation}
Substituting these expressions and performing the angular
integration in the lateral wave-vector plane gives
Eq.~\eqref{eq:th_pressure_cor}.

The identity in Eq.~\eqref{eq:th_spectral_balance} follows from
the two homogeneous solutions $u_q$ and $v_q$ of
\begin{equation}
 u_q''=(q^2+\kappa^2)u_q,\qquad
 v_q''=(q^2+\kappa^2)v_q,
 \label{eq:app_fundamental_solutions}
\end{equation}
satisfying the left and right boundary conditions, respectively.
Their Wronskian $\mathcal W_q=u_q'v_q-u_qv_q'$ is constant.
With $z_<=\min(z,z')$ and $z_>=\max(z,z')$,
\begin{equation}
 g_q(z,z')=\frac{u_q(z_<)v_q(z_>)}{\mathcal W_q}.
 \label{eq:app_green_solutions}
\end{equation}
Consequently,
\begin{equation}
 g_q(z,z)=\frac{u_qv_q}{\mathcal W_q},\qquad
 \lim_{\substack{z'\to z\\z'\neq z}}
 \frac{\partial^2g_q(z,z')}{\partial z\partial z'}
 =\frac{u_q'v_q'}{\mathcal W_q}.
 \label{eq:app_green_point_split}
\end{equation}
Differentiating and using Eq.~\eqref{eq:app_fundamental_solutions}
gives
\begin{equation}
 \frac{d}{dz}\left(\frac{u_q'v_q'-q^2u_qv_q}{\mathcal W_q}\right)
 =\kappa^2(z)\frac{d}{dz}\left(\frac{u_qv_q}{\mathcal W_q}\right),
 \label{eq:app_spectral_identity}
\end{equation}
which gives Eq.~\eqref{eq:th_spectral_balance}. Combining this
identity with Eqs.~\eqref{eq:th_pressure_cor} and
\eqref{eq:th_cor_mu_planar} gives Eq.~\eqref{eq:th_cor_balance}.

\subsection{Local mechanical balance}\label{app:force_balance}

Differentiating Eqs.~\eqref{eq:th_el_ions} and \eqref{eq:th_el_dipoles}
within the species-accessible regions and integrating over molecular
orientations gives
\begin{align}
 \frac{dP_{\mathrm{id}}}{dz}={}&
 -\sum_{i\in\{+,-,s\}}n_i\frac{d\mu_i^{\mathrm{FMT}}}{dz}
 \nonumber\\
 &-\sum_{i\in\{+,-\}}n_i\frac{d\mu_i^{\mathrm{cor}}}{dz}
 +\rho_{\mathrm{free}}E+b_s,
 \label{eq:app_id_gradient}
\end{align}
where $\rho_{\mathrm{free}}=e(n_+-n_-)$. The FMT stress
identity reads\cite{BudkovKalikin2026}
\begin{equation}
 \frac{dP_{\mathrm{FMT}}}{dz}
 =\sum_{i\in\{+,-,s\}}n_i\frac{d\mu_i^{\mathrm{FMT}}}{dz}.
 \label{eq:app_fmt_identity}
\end{equation}
The Poisson equation yields
\begin{equation}
 \frac{dP_{\mathrm M}}{dz}
 =-E(\rho_{\mathrm{free}}+\rho_s).
 \label{eq:app_maxwell_gradient}
\end{equation}
Adding Eqs.~\eqref{eq:app_id_gradient}, \eqref{eq:app_fmt_identity},
\eqref{eq:app_maxwell_gradient}, \eqref{eq:app_chord_balance}, and
\eqref{eq:th_cor_balance} gives the mechanical equilibrium condition,
Eq.~\eqref{eq:th_mechanical_balance}, away from the hard-wall
contact planes.

\bibliographystyle{aipnum4-2}
\bibliography{references}

\end{document}